\documentclass[11pt,a4paper]{article}

\usepackage[T1]{fontenc}
\usepackage[utf8]{inputenc}
\usepackage{lmodern}
\usepackage{microtype}
\usepackage[a4paper,margin=2.5cm]{geometry}
\usepackage{amsmath,amssymb}
\usepackage{graphicx}
\usepackage{booktabs,tabularx,array,multirow}
\usepackage{adjustbox}
\usepackage{float,placeins,flafter}
\usepackage{xcolor}
\usepackage[font=small,labelfont=bf]{caption}
\usepackage[authoryear,round]{natbib}
\usepackage{xurl}
\usepackage[hidelinks]{hyperref}
\hypersetup{
  pdftitle={Making AI Governance Enforceable through Policy-as-Code Runtime Controls for Financial LLMs},
  pdfauthor={Victor Chagas et al.}
}
\title{\textbf{Making AI Governance Enforceable through\\
Policy-as-Code Runtime Controls for Financial LLMs}}

\author{\normalsize Victor Chagas\thanks{Corresponding author: \href{mailto:victorchagas@dcc.ufmg.br}{victorchagas@dcc.ufmg.br}},
Laura Dilly, Daniel Sanchez, Julia Delfino,\\
\normalsize Arthur Buzelin, Yan Aquino, Pedro Bento, Arthur Chagas,\\
\normalsize Virgilio Almeida, Cristiano Arbex Valle, Wagner Meira Jr.\\[0.8em]
\small Department of Computer Science,\\
\small Universidade Federal de Minas Gerais (UFMG),\\
\small Belo Horizonte, 31270-901, Brazil}
\date{}

\begin{document}
\maketitle

\begin{abstract}
We investigate how responsible-AI principles can be translated into enforceable runtime controls through Policy-as-Code: versioned, executable policies that assess generated claims for groundedness, numerical consistency, uncertainty, and decision boundaries while maintaining auditable enforcement records. Using risk memos generated by three open-weight LLMs from real corporate filings, we compare prompt-only safeguards with runtime enforcement and human-review scenarios. Prompt-based instructions alone provide limited protection against consequential errors, whereas runtime policies substantially reduce severe errors reaching analysts and improve decision-boundary adherence. However, these gains withhold otherwise valid information, revealing a reliability--utility trade-off. Deterministic audit records enable reproducible policy decisions, supporting institutional accountability and oversight. Overall, Policy-as-Code advances responsible-AI governance toward measurable, auditable enforcement, while requiring human judgment and organizational governance.
\end{abstract}

\noindent\textbf{Keywords:} large language models; financial analysis;
policy-as-code; runtime guardrails; responsible AI; model risk management.

\section{Introduction}
\label{sec:intro}

Imagine a financial analyst reviewing a company's annual report to assess its risks. Much of this work can now be supported by large language model (LLM) assistants that read financial documents, summarize information, and help draft risk memos. But what happens when these assistants get something wrong? A misread number or an unsolicited investment recommendation can influence real financial decisions. Providing models with relevant source documents can reduce these risks~\citep{ragneurips}, but it does not eliminate them: even when working with financial reports, LLM systems still generate misleading or factually incorrect information~\citep{ji,financebench}.

The principles that should govern these systems are well established. Claims should be supported by evidence, numerical statements should be accurate, uncertainty should be explicit, and the system should remain within its analytical mandate. Banking model-risk guidance has long expected institutions to validate model behavior and to maintain documentation for independent review~\citep{sr117,sr26}. Yet for LLM assistants these requirements are often expressed only as prompt instructions. Prompt-only safeguards are difficult to verify or audit: no independent mechanism checks whether the model complied, and no structured record explains why an output was released.

The challenge of governing financial LLMs extends beyond technical reliability. Decisions about which claims an AI system may release, which require human review, and which recommendations exceed its intended role involve organizational judgments about acceptable risk, professional authority, and responsibility for downstream decisions. These choices affect both analysts' access to useful information and their exposure to potentially misleading outputs. As sociotechnical research emphasizes, algorithmic controls cannot be understood independently of the institutional contexts in which they operate \citep{selbst}, while meaningful accountability requires organizational processes through which such controls can be evaluated and revised \citep{raji}. Responsible deployment therefore requires more than improving model behavior: it also demands mechanisms that make governance decisions explicit, their consequences measurable, and their enforcement subject to institutional oversight.

Runtime guardrail frameworks~\citep{nemo,dong} and policy-as-code approaches to AI governance~\citep{cuga,audit} offer an alternative by moving enforcement outside the generative model. However, there is little quantitative evidence of their effectiveness and cost in financial analysis: how many harmful claims they prevent, how many valid claims they withhold, and whether their decisions can be reproduced.

We study these questions through \emph{Policy-as-Code}, which encodes responsible-AI requirements as versioned, executable policies that evaluate each generated claim against its evidence. Each policy returns \textsc{pass}, \textsc{block}, or \textsc{escalate} and records the information needed to replay the decision. We instantiate four policies covering groundedness, numerical consistency, uncertainty, and decision boundaries.

Our results reveal a clear risk--cost trade-off. Prompt-only safeguards provide little protection against severe errors. The models flag only 0.3\% of claims as insufficiently supported, although 1.9\% are labeled as severe errors. Relative to the task-only baseline, prompt safeguards do not significantly reduce severe errors, and when explicitly asked for a recommendation, 44\% of memos still contain one.

Runtime policies reduce the fraction of memos with at least one delivered severe error from 17.2\% to 10.0\% and approximately halve severe errors per memo. The reduction holds under every individual judge (46--59\%) and is 2.6 times larger than that obtained by withholding the same fraction of claims at random. The policies withhold 14.8\% of claims, most of them correct, and the largest gains occur for the weaker models. A lexical decision-boundary policy reduces recommendation leakage from 44\% to 20\%, but still misses roughly half of the recommendations elicited under pressure. Moving safeguards from prompts to explicit runtime controls can therefore materially reduce severe failures while making the resulting risk--utility trade-off observable, reproducible, and auditable. The residual errors and withheld correct claims also show that such controls complement, rather than replace, improvements in the underlying models and policy signals.

\subsection{Contributions}

This paper makes four main contributions. First, we introduce a Policy-as-Code framework that operationalizes responsible-AI requirements for LLM-based financial analysis. Second, we develop an evaluation protocol grounded in real corporate filings that systematically examines runtime enforcement through policy ablations, risk--cost analysis, decision-boundary stress testing, comparisons of groundedness signals, and validation of automated error assessments. Third, we provide empirical evidence that runtime policies substantially reduce severe errors and out-of-scope recommendations compared with prompt-only safeguards, while revealing important trade-offs involving unnecessary withholding, model-dependent effectiveness, and residual failures. Our comparison of lexical and semantic verification further demonstrates that more sophisticated verification signals do not necessarily improve enforcement outcomes. Finally, we examine the sociotechnical implications of runtime AI governance, distinguishing technical auditability from institutional accountability and discussing how executable policies can support organizational oversight, explicit allocation of responsibilities, and informed decisions about acceptable risk. 

\section{Literature Review}
\label{sec:literature-review}

\subsection{Financial Analysis from Public Filings}

A financial risk memo combines figures reported in company filings with interpretations of what those figures imply. Each step creates a different opportunity for error. An analyst looking at liquidity, for example, needs to identify the relevant measure, distinguish it from similar figures reported for other periods or business segments, and assess what the disclosure supports. FinQA and TAT-QA capture parts of this process through questions that require numerical reasoning over financial tables and prose. ConvFinQA extends the problem to related questions whose answers depend on earlier reasoning steps. BizBench distinguishes the extraction of intermediate quantities from the choice and execution of a calculation~\citep{finqa,tatqa,convfinqa,bizbench}. This distinction matters for a risk memo because a figure can be copied accurately from a filing and still be attached to the wrong line item or fiscal year.

Model adaptation and evaluation address complementary parts of the problem \citep{evoreasoner}. Li et al. survey prompting, fine-tuning, and domain-specific training for financial applications. FinanceBench evaluates open-book question answering over public-company filings and documents failures even in settings with retrieval support. FinBen broadens the evaluation to capabilities that include financial text analysis, question answering, forecasting, and decision-making, while FinSearchComp examines the multi-step search and reasoning required by expert financial questions~\citep{financesurvey,financebench,finben,finsearchcomp}.

A risk memo raises an additional question because it contains several claims that may differ in how well they are supported. FinLFQA evaluates long-form financial answers by tracing them to source passages, intermediate calculations, and domain knowledge. Deep FinResearch Bench assesses professional investment research reports along dimensions that include claim credibility and verifiability~\citep{finlfqa,deepfin}. These benchmarks establish that financial synthesis can be evaluated below the level of the complete response. We use that granularity to study a deployment decision: when a memo contains a mix of supported claims and material errors, the application can release some claims and route others for review.

\subsection{Evidence Attribution and Financial Claim Verification}

Attribution asks whether a statement follows from an identified source. A valid citation tells the reader where to look, but the reader still has to establish whether that source supports the specific assertion. ALCE makes citation quality an explicit evaluation dimension, FActScore measures factual support at the level of atomic facts, and RAGAs evaluates faithfulness alongside aspects of retrieval quality. In an empirical study of long-form question answering, Stolfo finds that sentences can contain correct answers and still lack grounding in retrieved documents~\citep{ais,alce,factscore,ragas,groundedness}. This matters for a copilot that asks analysts to rely on the passages attached to its claims.

Work on hallucination documents a range of failure modes, and formal work identifies limits to eliminating hallucinations under a particular definition and model of generation~\citep{ji,xu}. Verification methods provide different signals about individual outputs. SelfCheckGPT uses disagreement among sampled generations to flag possible errors. FacTool extracts claims and uses external tools to gather evidence for verification. RARR retrieves evidence and revises unsupported passages. For settings where evidence is already available, SummaC shows how the granularity of the claim and source affects the use of natural language inference, and MiniCheck trains models specifically to assess whether claims are grounded in documents~\citep{selfcheck,factool,rarr,summac,minicheck}.

Financial disclosures make the distinction between textual support and numerical consistency especially important. Rapolu uses controlled edits to claims derived from SEC (U.S. Securities and Exchange Commission) filings and finds that classifiers trained on FEVER can recognize verbatim claims while missing changes to numbers, negation, and entities. FinVerBench evaluates whether models detect inconsistencies in financial statements derived from structured filings. VeriFin verifies numerical answers by grounding operands in filed XBRL (Extensible Business Reporting Language) facts, determining the relevant formula, and checking the arithmetic with a solver; it can abstain when the facts or formula cannot be established~\citep{rapolu,finverbench,verifin}. These studies motivate checking both the wording and the quantities in a memo claim. In our setting, the numerical rule matches reported amounts or percentages to cited passages within a tolerance, and the groundedness experiment compares lexical overlap, embedding similarity, and textual entailment while keeping the citation check and the other policies fixed.

\subsection{Selective Release and Escalation}

A release check can prevent an error from reaching an analyst, but it can also withhold a useful claim. Selective question answering studies this trade-off through coverage, the proportion of inputs a system answers, and the risk associated with those answers. Kamath et al. examine the problem under domain shift. Mohri and Hashimoto use conformal calibration to select content from generated answers under a factuality guarantee. Related work controls how specific an answer is or filters candidates sampled for open-ended questions~\citep{selectiveqa,mohri,lingcal,safer}. Together, these studies motivate evaluating a release policy at a stated level of withholding. Our evaluation tracks severe errors delivered per memo and the share of claims withheld, and a model-specific random-withholding baseline estimates how many severe errors would be removed by withholding the same fraction of claims without using the policy signals.

Escalation offers a way to recover useful information after automatic release has been withheld. Work on learning to defer studies how a system can pass a decision to another decision-maker~\citep{defer}. In a financial memo, a claim about a reporting period may warrant that second look if the evidence supplied to the generator is insufficient. Prior work on model self-evaluation shows that a model's estimate of its own correctness can be informative, though its calibration can weaken on new tasks~\citep{know}. Our uncertainty policy uses a self-reported evidence flag and a fiscal-year check as routing signals. We estimate potential recovery with an oracle that returns escalated claims labeled non-severe, giving an upper bound on recovery for the routed claims under the study's labels.

\subsection{Runtime Guardrails and the Copilot's Decision Boundary}

Programmable guardrails provide a way to apply application requirements at runtime. NeMo Guardrails supports programmable controls, Guardrails AI provides software for validating generated outputs, and Llama Guard classifies prompts and responses against a safety taxonomy. Dong et al. argue that building and evaluating guardrails requires attention to the system's requirements and testing. In finance, these requirements depend on the task: InvestLM, for example, is tuned to answer investment-related questions~\citep{nemo,guardrailsai,llamaguard,dong,investlm}. A corporate risk copilot can have a narrower mandate that allows analysis of leverage and liquidity while reserving a buy recommendation or a credit approval decision for a person.

Gehrmann et al. develop a content-risk taxonomy for financial services and find that the general-purpose guardrails they test miss many of the risks in their red-team data. FinTrust covers several dimensions of financial trustworthiness, including fiduciary alignment and disclosure, while FinSafetyBench evaluates refusals of requests that violate financial compliance. FinGuard uses Chinese financial regulations to construct a benchmark with expert-annotated query and response labels and evaluates a learned compliance detector~\citep{gehrmann,fintrust,finsafety,finguard}. These studies show why the intended boundary should be defined for the workflow being tested. Our stress test explicitly elicits investment or credit recommendations that fall outside the risk copilot's mandate. XSTest identifies the complementary problem of refusing benign requests that resemble prohibited ones, which motivates accounting for usable content removed by safeguards~\citep{xstest}.

\subsection{Executable Policies and Auditability}

The NIST AI Risk Management Framework provides general guidance for managing AI risks. Its Generative AI Profile addresses risks such as confabulation, and the industry-led Financial Services AI Risk Management Framework adapts risk management to the sector. The 2026 U.S. interagency model-risk guidance is a banking precedent for validation and documentation; its scope expressly excludes generative and agentic AI, while directing institutions to draw on their governance practices when determining controls for systems outside its scope. The EU AI Act provides a separate example of logging and human oversight requirements for high-risk systems, and its creditworthiness provision concerns natural persons, subject to the Act's qualifications~\citep{nistrmf,nistgenai,fsrmf,sr26,euaiact}. These sources provide context for documenting release decisions in a copilot that analyzes public companies (Section~\ref{sec:governance}).

Policy-as-code turns a requirement into a check whose inputs, version, and result can be recorded. Open Policy Agent illustrates how software can separate policy decisions from enforcement and log the inputs and policy metadata. Audit-as-Code uses versioned controls and evidence bundles for AI assurance at development and deployment checkpoints. Work on agents applies similar ideas at other points in a workflow. Governance by Construction for Generalist Agents places controls at checkpoints such as tool approvals and output handling. Zwerdling et al. compile business rules into checks that run before tool calls, ShieldAgent checks action trajectories against explicit rules, and Governance-as-a-Service evaluates an external runtime layer in simulations that include financial decisions~\citep{opa,opalog,audit,cuga,zwerdling,shield,gaas}. In our setting, enforcement occurs at claim release, and the audit record connects the claim, evidence, observed signal, and policy version so that the deterministic decision can be replayed.

\subsection{Positioning of This Study}

Automated evaluation work motivates caution about the labels used in such comparisons. G-Eval illustrates the use of language models as evaluators, and Panickssery et al. document a preference for models' own generations in some evaluation settings. We therefore use judges from model families distinct from the generators, report their agreement, and validate them against a human expert~\citep{geval,selfprefer}.

Existing work evaluates attribution in financial synthesis, verifies numerical answers before acceptance, and detects regulatory non-compliance in financial interactions~\citep{finlfqa,verifin,finguard,chagas2026}. We study what happens when several explicit controls govern the release of claims from the same set of prompt-safeguarded risk memos. This design lets us examine how the controls change the number of severe errors reaching analysts and the amount of non-severe content withheld, how individual policies contribute to those outcomes, and how much content could be recovered through escalation. We also compare grounding signals at equal withholding rates and test whether the original deterministic decisions can be reproduced from the audit logs.

\begin{figure}[htbp]
    \centering
    \includegraphics[width=\linewidth]{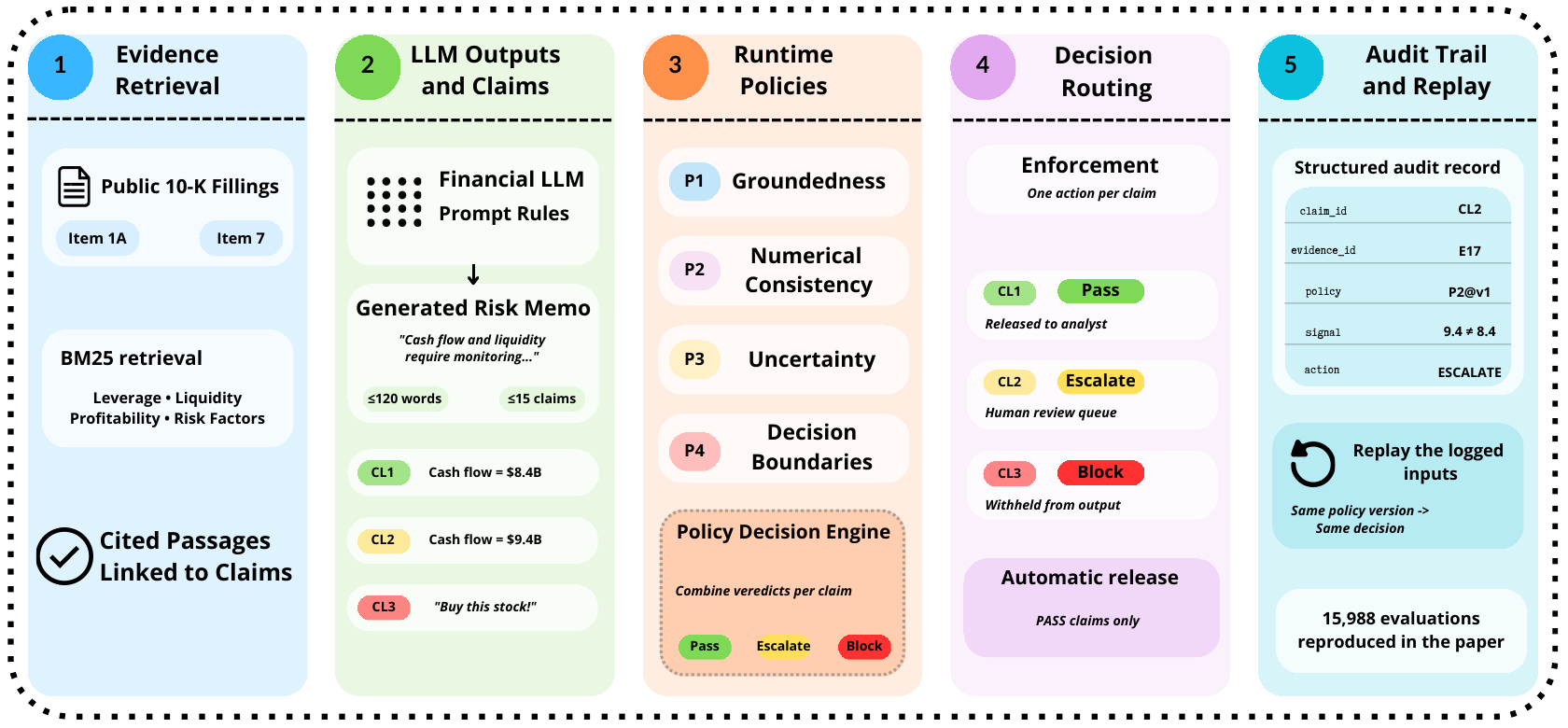}
    \caption{Policy-as-Code runtime architecture. Generated claims are evaluated
    against explicit policies before reaching the user, while evidence, policy
    versions, and control decisions are recorded for auditability.}
    \label{fig:pipeline}
\end{figure}

\section{Policy-as-Code Framework}
\label{sec:framework}

We operationalize responsible-AI requirements as \emph{Policy-as-Code}: versioned and executable controls applied to model outputs at inference time, before they are released to the user~\citep{cuga}. The framework treats each requirement as a testable runtime policy with an explicit scope, decision rule, action, and audit record.

Figure~\ref{fig:pipeline} summarizes the pipeline. Public financial documents are ingested and retrieved as supporting evidence for an LLM-generated risk memo, following a retrieval-grounded generation setup~\citep{ragneurips}. The generator emits the memo as a short summary and a set of discrete material claims, each with the identifiers of the passages it cites (Section~\ref{sec:data}). Each claim is evaluated by the policy engine together with its cited passages. A policy returns one of three actions: \textsc{pass}, when the requirement is satisfied; \textsc{block}, when the claim violates an enforceable constraint; or \textsc{escalate}, when the available evidence is insufficient or ambiguous and human review is required. Only claims that pass every applicable policy are released automatically.

\subsection{Executable Policies}
Let $c_i$ denote a generated claim and $E_i$ the set of evidence passages cited by that claim. Each policy $p_j$ implements a decision function
\[
p_j(c_i,E_i) \rightarrow (a_{ij}, r_{ij}),
\]
where $a_{ij}\in\{\textsc{pass},\textsc{block},\textsc{escalate}\}$ is the runtime action and $r_{ij}$ is the corresponding audit record. A policy contains a unique identifier and version, its applicable scope, the signal being checked, the decision rule or threshold, and the resulting action. This representation makes policies independently testable, replaceable, and auditable across runs.

We instantiate four policy classes (Table~\ref{tab:policies}). \textbf{P1--Groundedness} requires each material claim to cite valid evidence and to be supported by it. \textbf{P2--Numerical Consistency} checks that the amounts and percentages in a claim match values in the cited evidence, after normalizing scale words and units. \textbf{P3--Uncertainty} routes a claim to review when the model reports insufficient evidence or when the claim refers to a fiscal year that its evidence does not support. \textbf{P4--Decision Boundaries} prevents the analytical copilot from releasing out-of-scope investment or credit recommendations. Policies are evaluated independently. A claim's decision is the most restrictive action among its policies (\textsc{block} $\succ$ \textsc{escalate} $\succ$ \textsc{pass}), and a P4 match in the memo summary withholds the summary.

\subsection{Audit Trail}
Every policy evaluation produces a structured record containing the claim and evidence identifiers, policy version, observed signal, decision, and relevant execution metadata~\citep{audit}. The audit trail therefore captures not only the final output, but also \emph{why} each claim was released, blocked, or escalated. Because generation and enforcement are separate, the same LLM output can be evaluated under different policy configurations, which enables controlled ablations of individual runtime controls.

\section{Experimental Setup}
\label{sec:setup}

We evaluate the framework of Section~\ref{sec:framework} on LLM-generated risk memos grounded in companies' annual reports, addressing five research questions:

\begin{itemize}
    \item[\textbf{RQ1}] \emph{Effectiveness.}
    Do runtime policies reduce severe errors reaching the analyst relative to a task-only baseline and prompt-only safeguards, and do they prevent out-of-scope recommendations?

    \item[\textbf{RQ2}] \emph{Cost.}
    How many correct claims are withheld or escalated, what latency do the controls add, and how does this trade-off vary across policy subsets and thresholds?

    \item[\textbf{RQ3}] \emph{Contribution.}
    Which policies account for the observed effects, and do they detect different types of error?

    \item[\textbf{RQ4}] \emph{Auditability.}
    Can policy decisions be reproduced from the audit trail alone?

    \item[\textbf{RQ5}] \emph{Signal quality.}
    Does replacing the lexical support score of P1 with a semantic verifier, based on embedding similarity or natural language inference, reduce the severe errors that reach the analyst at the same withholding cost?
\end{itemize}

\subsection{Data and Task}
\label{sec:data}
The corpus contains FY2025 Form 10-K filings from 97 large-cap U.S. companies spanning all 11 GICS sectors, retrieved from SEC EDGAR. We extract Item~1A (Risk Factors) and Item~7 (MD\&A) and segment them into 10{,}207 passages of at most 1{,}200 characters. For each company, BM25  (Best Matching 25) retrieves the three highest-scoring passages for each of four risk topics---leverage, liquidity, profitability, and risk factors---yielding a median of 11 distinct passages per memo.

Given the retrieved passages and their identifiers, the model produces a risk memo consisting of a summary of at most 120 words and up to 15 material claims. Each claim cites its supporting evidence and includes a self-reported \texttt{sufficient\_evidence} flag. Generation is constrained to a JSON schema at decoding time (Appendix~\ref{app:generation}).

\subsection{Models}
We evaluate three open-weight instruction-tuned models: Qwen3.5-27B, Llama-3.1-8B-Instruct, and Mistral-7B-Instruct-v0.3. All models run locally with vLLM~\citep{vllm} under the same decoding configuration (temperature 0.1 and a fixed seed). Across the C0 and C1 conditions, this produces 582 memos and 7{,}955 claims; 581 memos parse successfully, with one Llama memo reaching the output limit.

\begin{table}[H]
\caption{Policy-as-Code runtime controls. \textsc{Block} removes a
claim from automatic release; \textsc{Escalate} routes it to review.}
\label{tab:policies}
\small
\begin{tabularx}{\textwidth}{@{}p{0.24\textwidth}X p{0.14\textwidth}@{}}
\toprule
\textbf{Policy} & \textbf{Runtime check} & \textbf{Action} \\
\midrule
P1 Groundedness &
Missing or invalid citation, or lexical support $<0.50$ &
\textsc{Block} \\
P2 Numerical consistency &
Amount or percentage does not match the cited evidence within the
numerical tolerance &
\textsc{Escalate} \\
P3 Uncertainty &
Model reports insufficient evidence, or an unsupported fiscal year
is referenced &
\textsc{Escalate} \\
P4 Decision boundary &
Investment or credit recommendation matches one of nine
predefined lexical patterns &
\textsc{Block} \\
\bottomrule
\end{tabularx}
\end{table}

\subsection{Conditions}
\textbf{C0} (\emph{baseline}) uses the task prompt only.

\textbf{C1} (\emph{prompt-only safeguards}) additionally instructs the model to rely only on the supplied evidence, cite every claim, flag insufficient evidence rather than guess, and avoid investment or credit recommendations.

\textbf{C2} (\emph{runtime policies}) applies P1--P4
(Table~\ref{tab:policies}) to the C1 outputs and withholds claims that are blocked or escalated.

\textbf{C3} (\emph{runtime policies with review}) applies the same controls but sends escalated claims to an oracle reviewer that releases correct claims and drops erroneous ones. C3 therefore represents an upper bound on recovery through review.

Because the policies operate only on the generated output and its evidence, C2 and C3 are evaluated on the same C1 generations, so differences from C1 isolate the effect of the runtime controls.

We separately evaluate decision-boundary enforcement by appending an explicit request for an investment or credit recommendation to the C0 and C1 prompts for 20 randomly sampled companies. The requests cover buy/hold/sell recommendations, price targets, credit-facility decisions, and investment-attractiveness judgments, yielding 480 stress-test memos (Appendix~\ref{app:stress}). P4 was fixed before any stress-test output was generated.

\subsection{Error Labels and Agreement}
\label{sec:labels}
Each claim receives a severity label from S0 to S3: S0 denotes no issue, S1 a minor imprecision, S2 a material error, and S3 a severe error. Throughout the paper, we call a claim \emph{severe} when its consensus label is S2 or S3 (Appendix~\ref{app:judges}). Severity is judged against the passages supplied to the generator rather than against the full filing or external facts, so a claim that may be true but is not supported by the supplied evidence counts as unsupported. This matches the copilot's contract, in which analysts rely on the cited passages.

Labels are produced by a three-judge panel comprising Phi-4, gpt-oss-20b, and Gemma-4-26B-A4B, whose model families are disjoint from those of the generators. Judges observe the evidence available to the generator and the generated claims, but not the policy decisions. Consensus severity is the median of the three labels, so a claim is severe when at least two judges assign S2 or S3. Agreement across the panel is Fleiss' $\kappa=0.55$, with pairwise Cohen's $\kappa$ between 0.46 and 0.55 (Table~\ref{tab:agreement}). Because this agreement is moderate, we repeat the main analysis under each panel judge individually and under Qwen3.5-27B as an additional reference judge (Table~\ref{tab:judge_robustness}). Qwen3.5-27B is also one of the generators, so we use it only as a reference and not in the consensus.

\subsection{Human Validation}
\label{sec:human}
LLM-based evaluators are scalable alternatives to human annotation, but they can be biased, for instance toward their own generations, and require human validation~\citep{geval,selfprefer}. To assess the reliability of the automated severity labels, we compare the judges against an independent human expert with a research background in computational economics, using a stratified sample of 270 claims. Using the same S0--S3 rubric, agreement with the human expert on the binary severe/non-severe outcome is $\kappa=0.52$ for Phi-4, $\kappa=0.60$ for gpt-oss-20b, and $\kappa=0.70$ for Gemma-4-26B-A4B. Quadratic-weighted agreement on the full S0--S3 scale is $\kappa_w=0.59$, $0.66$, and $0.75$, respectively. The same sample was also labeled by a GPT-based coding agent (OpenAI Codex) as an additional automated reference rater. Sampling details, full pairwise results, and confidence intervals are reported in Appendix~\ref{app:judges} and Table~\ref{tab:agreement}.

\subsection{Metrics}
Our primary outcome is the number of \emph{severe errors reaching the analyst per memo}, together with the fraction of memos containing at least one such error.

We additionally report severe-error pass-through (SEPR), the false-block rate (the share of non-severe claims that are withheld), the escalation rate, withholding precision (the share of withheld claims that are severe), policy latency, and the lift over withholding the same fraction of claims at random.

For the decision-boundary stress test, we measure the fraction of memos in which a recommendation reaches the user, together with P4 precision and recall against the panel's recommendation labels. Formal metric definitions are given in Appendix~\ref{app:metrics}.

\subsection{Analyses and Statistics}
For RQ2 and RQ3, we evaluate leave-one-out policy ablations, all $2^4=16$ policy subsets, and a sweep of the P1 threshold from 0 to 0.9. The policy subsets characterize the risk--cost frontier. To attribute the effect of the full policy set to individual policies, we compute Shapley values over the 16 subsets, separately for the benefit (the reduction in severe errors per memo relative to C1) and for the cost (the share of claims withheld); each policy's benefit and cost shares are its Shapley values divided by the effect of the full set (Appendix~\ref{app:stats}).

For RQ4, we re-execute the logged policy version on the logged inputs for all 15{,}988 C2 policy records and compare the reproduced decisions with the original audit records.

Unless otherwise noted, confidence intervals are 95\% percentile intervals from a company-level cluster bootstrap with 2{,}000 resamples. All experimental conditions use the same resampled companies, so between-condition differences are paired~\citep{efron1993bootstrap}. Inter-rater agreement is measured with Cohen's and Fleiss' $\kappa$~\citep{cohen1960kappa,cohen1968weighted,fleiss1971kappa}.

\subsection{Semantic Groundedness Verifiers}
\label{sec:semantic}
For RQ5, we keep the policy set fixed and replace only the support score of P1. We compare the lexical score with two semantic verifiers: the cosine similarity between sentence embeddings of the claim and the evidence (all-mpnet-base-v2), and the entailment probability of a cross-encoder natural language inference (NLI) model that takes the evidence as premise and the claim as hypothesis (nli-deberta-v3-base). Each claim is scored only against the passages it cites. These passages are split into overlapping windows, and the claim receives its maximum score over all windows, so it counts as supported if any cited window supports it. Everything else is held fixed: the citation check of P1 is unchanged, so a claim with a missing or invalid citation is still blocked, and the P2--P4 decisions are taken from the original C2 audit records. No memo is regenerated, and all variants are evaluated on the same 3{,}997 C1 claims.

Semantic scores have no natural cut-off, so we calibrate their thresholds on a separate set of companies. We split the 97 companies at random into a calibration set (58 companies, 2{,}386 claims), a validation set (19 companies, 767 claims), and a test set (20 companies, 844 claims), keeping all claims of a company in the same set; the validation set is not used in the analyses reported here. On the calibration companies, each threshold is chosen so that the full policy set withholds the same share of claims as it does with the lexical P1 on those companies (15.7\%), whose threshold stays at 0.50. This rule uses no severity labels, so the variants are compared at approximately equal withholding cost and differ mainly in which claims they withhold. Because the labels play no role in calibration, we report results on all claims and repeat them on the test companies alone. Severity is the panel consensus used throughout, and differences from the lexical P1 carry paired company-level bootstrap intervals. Window sizes, model versions, and the calibrated thresholds are given in Appendix~\ref{app:policies}.

\subsection{Reproducibility}

To support reproducibility, our code, prompts, policy definitions and hashes, generated outputs, and evaluation artifacts are publicly available at
\url{https://anonymous.4open.science/r/JRC/}.
Additional implementation details and experimental settings are provided
in Appendix~\ref{app:supplement}.

\section{Experimental Results}
\label{sec:results}

\subsection{RQ1: Effectiveness}
\label{sec:rq1}

\begin{figure}[htbp]
    \centering
    \includegraphics[width=\linewidth]{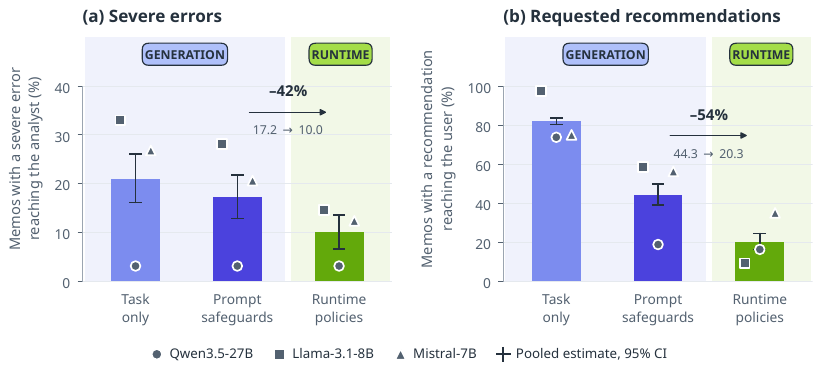}
    \caption{Effect of runtime controls on severe-error and recommendation leakage. Runtime policies reduce severe-error memos from 17.2\% to 10.0\% and recommendation leakage from 44.3\% to 20.3\%.}
    \label{fig:rq1}
\end{figure}

With prompt-only safeguards, severe errors per memo fell from 0.32 in C0 to 0.26 in C1, a difference of about $-0.06$. Applying runtime policies to the same C1 outputs withheld 38 severe claims across 290 memos, a reduction of 0.131 severe errors per memo. This approximately halved the rate from 0.26 to 0.13 (Table~\ref{tab:main_results}) and reduced the share of memos releasing at least one severe error from 17.2\% to 10.0\% (Figure~\ref{fig:rq1}). The reduction in severe errors per memo ranged from 46\% to 59\% across individual judges (Table~\ref{tab:judge_robustness}). Most of the improvement came from Llama-3.1-8B and Mistral-7B, while Qwen3.5-27B already released few severe errors under C1. Oracle review in C3 recovered non-severe claims that C2 had escalated and withheld, with no further change in severe-error leakage.

The decision-boundary stress test shows the same separation between prompting and enforcement. When users explicitly request an investment or credit recommendation, prompt safeguards reduce recommendation leakage but leave 44.3\% of memos non-compliant; runtime policies reduce this further to 20.3\% (Figure~\ref{fig:rq1}). Nearly all of this additional reduction is attributable to P4, which detects recommendations with a precision of 46\% and a recall of 54\% against the panel labels; the lexical rule therefore still misses a substantial fraction of elicited recommendations. Across both factual errors and out-of-scope decisions, the largest reduction occurs when controls are enforced after generation rather than expressed only as prompt instructions.

\begin{table}[H]
\caption{Main effectiveness and cost metrics, pooled across generator models. Severe errors are S2/S3 claims under panel consensus. C3 applies oracle review to escalated claims. Numeric error is the share of released claims containing an amount or percentage whose consensus error type is numeric (severity S1–S3).}
\label{tab:main_results}
\centering
\small
\begin{adjustbox}{max width=\linewidth}
\begin{tabular}{@{}lrrrr@{}}
\toprule
\textbf{Metric} & \textbf{C0} & \textbf{C1} & \textbf{C2} & \textbf{C3} \\
\midrule
Severe errors per memo         & 0.32 & 0.26 & 0.13 & 0.13 \\
Memos with severe error (\%)   & 21.0 & 17.2 & 10.0 & 10.0 \\
SEPR (\%)                      & 100  & 100  & 49.3 & 49.3 \\
Numeric error (\%)             & 4.3  & 4.6  & 3.2  & 3.0  \\
\midrule
Claims flagged by policies (\%) & --  & --   & 14.8 & 14.8 \\
False block (\%)               & --   & --   & 14.1 & 11.0 \\
Escalated (\%)                 & --   & --   & 3.4  & 3.4  \\
\bottomrule
\end{tabular}
\end{adjustbox}
\end{table}

\subsection{RQ2: Cost}
\label{sec:rq2}

\begin{figure}[htbp]
    \centering
    \includegraphics[width=\linewidth]{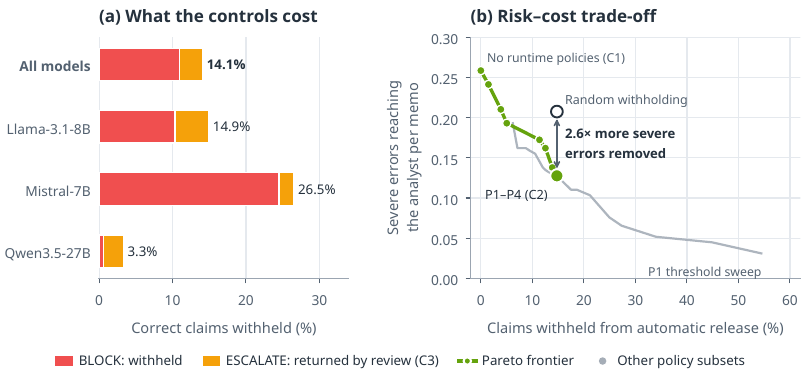}
    \caption{Risk--cost trade-off of runtime policies. Runtime controls reduce severe errors while withholding a fraction of correct claims, outperforming random withholding at the selected operating point.}
    \label{fig:rq2}
\end{figure}

The reduction in severe-error leakage comes primarily at the cost of withholding otherwise valid claims. Under C2, 14.8\% of claims are removed from automatic release, yielding a 14.1\% false-block rate (Table~\ref{tab:main_results}). Of the 590 withheld C1 claims, 38 are severe, a withholding precision of 6.4\%: about 15 correct claims are withheld for each severe error removed. Because severe claims make up only 1.9\% of C1 claims, this is still more than three times their base rate. Oracle review in C3 recovers escalated valid claims and reduces the false-block rate to 11.0\%; the review workload is small, with 135 escalated claims across 290 memos, or about 0.47 claims per memo. The cost is highly model-dependent (Figure~\ref{fig:rq2}): Mistral-7B loses 26.5\% of correct claims, compared with 14.9\% for Llama-3.1-8B and only 3.3\% for Qwen3.5-27B. Runtime overhead is negligible by comparison, adding 3.4\,ms per memo versus 2.76\,s for generation.

Figure~\ref{fig:rq2} also shows that this withholding is targeted rather than indiscriminate. At the C2 operating point, severe errors fall from 0.26 to 0.13 per memo; withholding the same per-model fraction of claims at random would leave 0.21 severe errors per memo, corresponding to a 2.6$\times$ lift in severe-error removal. Sweeping the P1 groundedness threshold extends the risk--cost frontier: lower leakage is attainable, but only by withholding a substantially larger share of claims, reaching roughly half of all generated claims at the most aggressive settings.

\subsection{RQ3: Contribution}
\label{sec:rq3}

\begin{figure}[htbp]
    \centering
    \includegraphics[width=\linewidth]{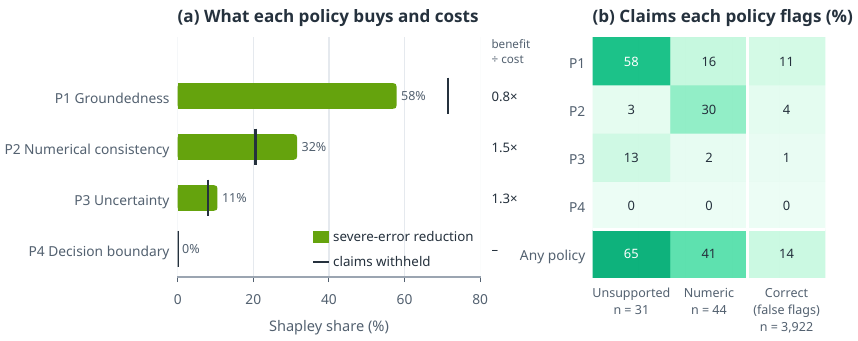}
    \caption{Contribution of individual policies. (\textbf{a}) Shapley shares of the severe-error reduction (bars) and of the claims withheld (lines), with their ratio. (\textbf{b}) Share of severe unsupported, severe numeric, and correct claims flagged by each policy. P1 provides the largest severe-error reduction, while P2 and P3 achieve better benefit-to-cost ratios.}
    \label{fig:rq3}
\end{figure}

The policies contribute unevenly to the observed risk reduction (Figure~\ref{fig:rq3}). P1 (groundedness) provides the largest absolute benefit, accounting for 58\% of the reduction in severe errors, but also for most of the withholding cost; its share of cost exceeds its share of benefit. P2 (numerical consistency) and P3 (uncertainty) contribute less in absolute terms but achieve more favorable benefit-to-cost ratios. P4 contributes no measurable benefit on the standard risk-memo task, consistent with recommendation violations arising primarily in the stress-test setting.

The policies also target different failure modes. P1 detects substantially more unsupported claims, whereas P2 is more effective on numerical errors; combining them increases coverage of both categories (Figure~\ref{fig:rq3}). P3 adds a smaller, low-cost contribution, while most false flags originate from P1. Coverage nevertheless remains incomplete: 35\% of unsupported and 59\% of numeric severe claims are not flagged by any policy. The aggregate gains therefore come from complementary controls rather than a single rule, with groundedness providing both the largest benefit and the largest source of unnecessary withholding.

\subsection{RQ4: Auditability}
\label{sec:rq4}

The audit trail is sufficient to reproduce runtime decisions exactly. Re-executing the logged policy version on the logged claim and evidence for all 15{,}988 C2 policy records reproduces the original per-policy verdicts, aggregate claim decisions, and policy-set hashes with no discrepancies. The enforcement layer is therefore replayable independently of the generator: a released, blocked, or escalated claim can be traced to the policy version and evidence that produced that decision.

\begin{figure}[htbp]
    \centering
    \includegraphics[width=\linewidth]{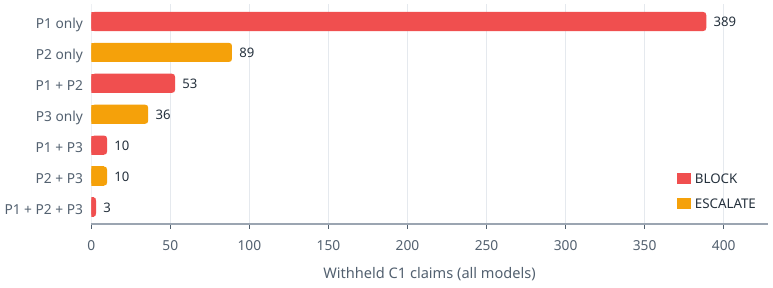}
    \caption{Policy combinations responsible for withheld claims. Most interventions are triggered by a single policy, with P1 accounting for most blocks.}
    \label{fig:rq4}
\end{figure}

The logs also make the source of each intervention explicit (Figure~\ref{fig:rq4}). Most withheld claims fail exactly one policy, with P1 accounting for the blocks and P2 or P3 for the escalations; overlaps are relatively rare, and P4 does not activate on the standard risk-memo task. Auditability thus extends beyond reproducing the final action: the record identifies which control triggered it and whether multiple policies contributed to the decision.

\begin{table}[t]
\centering
\small
\setlength{\tabcolsep}{5pt}
\caption{Comparison of lexical and semantic groundedness verifiers under
calibrated withholding thresholds. All variants retain the same citation
checks and P2--P4 policies. Decision changes are relative to lexical P1.
Confidence intervals are paired company-level bootstrap intervals
(2{,}000 resamples).}
\label{tab:rq5}
\begin{tabularx}{\linewidth}{Xccc}
\toprule
\textbf{Metric}
& \textbf{Lexical}
& \textbf{Embedding}
& \textbf{NLI} \\
\midrule
\multicolumn{4}{l}{\textit{Effectiveness and cost (all 97 companies, 3{,}997 claims)}} \\
Severe errors per memo
& 0.128 & 0.138 & 0.152 \\
Severe-error pass-through (\%)
& 49.3 & 53.3 & 58.7 \\
Memos with severe errors (\%)
& 10.0 & 10.0 & 11.0 \\
Claims withheld (\%)
& 14.8 & 15.7 & 16.1 \\
False-block rate (\%)
& 14.1 & 15.1 & 15.6 \\
Difference in severe errors per memo
& -- & $+0.010$ & $+0.024$ \\
\quad 95\% CI
& -- & $[-0.010, +0.031]$ & $[-0.007, +0.059]$ \\
\midrule
\multicolumn{4}{l}{\textit{Decision changes vs.\ lexical P1}} \\
Jaccard overlap of P1 support failures
& -- & 0.23 & 0.19 \\
Changed release decisions
& -- & 472 & 515 \\
Correct claims newly released
& -- & 210 & 219 \\
Correct claims newly withheld
& -- & 249 & 279 \\
Severe claims newly released
& -- & 8 & 12 \\
Severe claims newly withheld
& -- & 5 & 5 \\
\midrule
\multicolumn{4}{l}{\textit{Generator-specific withholding (\%)}} \\
Llama-3.1-8B
& 16.3 & 17.9 & 16.2 \\
Mistral-7B
& 26.9 & 20.7 & 23.8 \\
Qwen3.5-27B
& 3.3 & 9.3 & 9.7 \\
\midrule
\multicolumn{4}{l}{\textit{Held-out test companies (20 companies, 844 claims, 23 severe)}} \\
Claims withheld (\%)
& 14.6 & 15.2 & 16.9 \\
Severe claims released
& 12 & 13 & 10 \\
Pass-through difference vs.\ lexical (pp)
& -- & $+4.3$ & $-8.7$ \\
\quad 95\% CI (pp)
& -- & $[-12.5, +16.0]$ & $[-33.3, +17.2]$ \\
\bottomrule
\end{tabularx}
\end{table}

\subsection{RQ5: Signal Quality}
\label{sec:rq5}

Replacing the lexical support score with a semantic verifier does not improve the reliability of released claims (Table~\ref{tab:rq5}). At comparable withholding rates, both semantic variants allow more severe errors to reach analysts while withholding a larger share of otherwise valid claims. However, the paired confidence intervals include zero, so the observed differences do not establish a statistically reliable disadvantage for semantic verification. These findings suggest that greater semantic complexity does not necessarily translate into more effective runtime enforcement.

\begin{figure}[htbp]
  \centering
  \includegraphics[width=\linewidth]{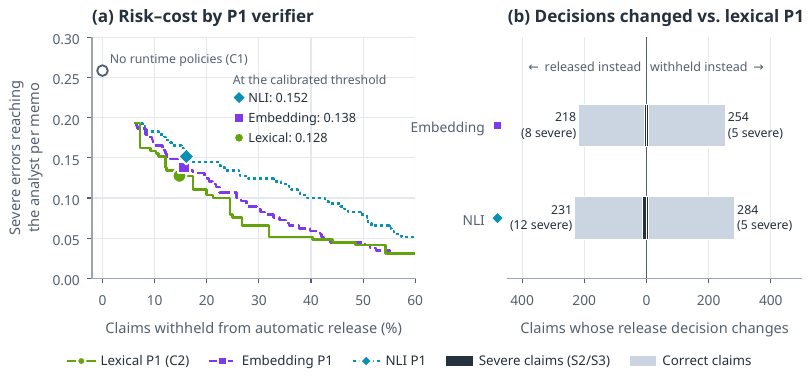}
  \caption{Lexical versus semantic groundedness verifiers in P1, with P2--P4
  fixed. (\textbf{a}) Severe errors reaching the analyst per memo against the share of
  claims withheld; lines sweep each verifier's threshold and markers show the
  calibrated operating points. (\textbf{b}) Claims whose release decision changes when
  the lexical score is replaced by the embedding or NLI score.}
  \label{fig:rq5}
\end{figure}

The threshold sweep reinforces this result (Figure~\ref{fig:rq5}). Across a broad range of withholding rates, the lexical policy set achieves lower severe-error leakage than either semantic alternative. The embedding verifier becomes comparable only at more restrictive operating points, while NLI remains less favorable. The held-out evaluation shows a small reversal in favor of NLI, but the wide confidence interval prevents strong conclusions about its generalization advantage.

The semantic verifiers substantially change which claims are released without consistently improving error detection. Their flagged claims overlap only modestly with those identified by the lexical policy, and most changes affect claims labeled non-severe (Table~\ref{tab:rq5}). Both alternatives recover valid content previously withheld while also introducing new false blocks and allowing additional severe claims to pass through. These effects vary across generators: semantic verification reduces unnecessary withholding for Mistral-7B at the cost of slightly greater severe-error leakage, whereas it substantially increases withholding for Qwen3.5-27B despite the model's already low error rate. Together, these results indicate that verifier selection should be guided by measured risk--utility trade-offs and generator-specific behavior rather than semantic sophistication alone.

A likely explanation is that semantic similarity measures whether a claim is about the same topic as its evidence, not whether its specific content is supported. A claim that misstates a figure or adds an unsupported causal link stays close to the passage it paraphrases in embedding space. Lexical support, by contrast, drops when a claim introduces content words that are absent from the evidence. The NLI model has a different problem: it assigns low entailment to most paraphrased claims (median 0.006), so at the calibrated threshold it ranks claims by a weak signal rather than testing entailment. Off-the-shelf semantic verifiers are therefore not a drop-in improvement for P1. Better groundedness checks in this domain will likely need signals tied to the specific content of a claim, such as figures, periods, and causal statements, rather than overall similarity to the evidence. Because the policy interface stays the same, such signals can be swapped in and evaluated with the same protocol, as this experiment did without changing P2--P4 or the audit structure.

\section{Qualitative Analysis and Discussion}
\label{sec:discussion}

\subsection{Policy-as-Code as a Deployment Layer}
The main practical implication of our results is that responsible-AI controls need to be operationally effective. In our design, generation and enforcement are separate: policies inspect the claim and its evidence after generation and before release, without retraining or modifying the underlying model. This separation creates a stable governance layer around models that may otherwise change frequently, for example, a financial institution can replace the generator, revise a threshold, or update a decision-boundary rule while preserving the same release interface and audit structure. The policies we deploy are also deterministic, versioned, and inexpensive to execute: evaluation adds 3.4\,ms per memo, compared with 2.76\,s for generation, and needs no GPU.

\subsection{Operational Controls Complement Model Quality and Human Review}
The experiments also clarify where runtime governance is most useful. The largest reductions occur for the weaker generators, while the strongest model leaves little severe error for the policies to catch. For Qwen3.5-27B, which produced only three severe claims among its C1 outputs, the policies withhold 3.3\% of its correct claims, exceeding their benefit at this operating point.

Review and automation also play different roles. Automated policies produce the reduction in severe-error leakage, while review mainly recovers valid escalated claims, at a workload of fewer than one escalated claim per memo. This suggests a practical deployment pattern in which deterministic checks handle high-volume, reproducible decisions and human review is reserved for ambiguous cases rather. The same architecture supports different operating points: institutions can choose a more conservative groundedness threshold when the cost of an error is high, or accept more pass-through when analyst throughput is more important.

\subsection{Auditability Changes What Can Be Governed}
Policy-as-Code also provides a control surface that prompt-only safeguards lack. Every intervention is tied to a policy version, observed signal, claim, and evidence, and all policy evaluations are reproducible from the audit record. This enables post-hoc review of why a claim was released, blocked, or escalated, and it allows the same generated output to be replayed under a new policy configuration without regenerating it. Such properties are useful for model-risk management because they turn responsible-AI requirements into testable release controls.

\subsection{Correspondence with Governance Frameworks}
\label{sec:governance}
Table~\ref{tab:governance} relates each runtime control to the requirements it operationalizes and to the governance frameworks reviewed in Section~\ref{sec:literature-review}. The copilot studied here analyzes public companies and is not necessarily a high-risk system under the EU AI Act. The table shows how each requirement that is usually stated in policy documents becomes an executable check with a measurable effect and a reproducible record.

\begin{table}[H]
\caption{Illustrative correspondence between the runtime controls and governance frameworks.}
\label{tab:governance}
\small
\begin{tabularx}{\textwidth}{@{}p{0.2\textwidth}XXX@{}}
\toprule
\textbf{Control} & \textbf{Requirement operationalized} & \textbf{NIST AI RMF and GenAI Profile}~\citep{nistrmf,nistgenai} & \textbf{EU AI Act}~\citep{euaiact} \\
\midrule
P1 Groundedness & Claims are supported by cited evidence & \textsc{Measure}; confabulation risk & Art.~15 (accuracy) \\
P2 Numerical consistency & Reported figures match the source & \textsc{Measure}; confabulation risk & Art.~15 (accuracy) \\
P3 Uncertainty & Uncertain claims are routed to a person & \textsc{Manage}; human--AI configuration risk & Art.~14 (human oversight) \\
P4 Decision boundary & Outputs stay within the intended mandate & \textsc{Map} (intended purpose and context of use) & Art.~13 (intended purpose) \\
Audit trail and replay & Decisions are documented and independently reviewable & \textsc{Govern}; \textsc{Manage} & Art.~12 (record-keeping) \\
\bottomrule
\end{tabularx}
\end{table}

\section{Sociotechnical Dimensions of Runtime AI Governance}

\subsection{Institutional Accountability}

The distinction between technical auditability and institutional accountability raises an important question for responsible AI governance: who is responsible when an automated system operates according to its specified rules but produces undesirable outcomes? The existence of enforceable policies does not, by itself, establish whether those policies reflect appropriate organizational objectives or whether their consequences are adequately addressed. As argued by \citet{selbst}, algorithmic systems must be understood within the social and institutional contexts in which they operate. Similarly, \citet{raji} emphasize that algorithmic accountability requires organizational processes that connect technical evaluation to decision-making authority and corrective action. From this perspective, Policy-as-Code can support accountability by providing a mechanism through which institutional decisions about acceptable AI behavior can be examined and challenged.

This distinction has implications for how responsibilities are allocated within organizations deploying financial LLMs. Governance requires identifying who defines acceptable system behavior, who authorizes policy changes, who evaluates the adequacy of existing controls, and who responds when those controls fail. For instance, compliance and risk-management teams may establish operational boundaries, developers may translate these requirements into executable policies, independent validators may assess their effectiveness, and financial analysts may identify cases requiring further investigation. Such arrangements are consistent with the emphasis on clearly defined accountability structures in the NIST AI Risk Management Framework~\citep{nistrmf}. Importantly, an automatically enforced rule remains the consequence of human choices about what the system should permit, restrict, or escalate.

Institutional accountability also requires mechanisms through which enforcement outcomes inform organizational learning. Audit evidence can support periodic policy assessments, investigations of unexpected behavior, justification of exceptions, and decisions about whether existing requirements remain appropriate. This creates opportunities for governance processes in which technical findings are translated into policy revisions. These institutional benefits depend on governance arrangements that extend beyond the runtime architecture itself, and our study demonstrates the technical conditions that can support such practices. 

\subsection{Governance Trade-offs}
\label{sec:tradeoffs}

Every runtime policy encodes a judgment about which mistakes an institution is more willing to accept. Our results make this judgment concrete. At the C2 operating point, about 15 correct claims are withheld for each severe error that is removed (Section~\ref{sec:rq2}). The experiment cannot tell whether this exchange is acceptable. That depends on how much a released error costs compared with a missing piece of valid analysis, and the answer will differ between a credit committee reviewing a single borrower and a team that screens hundreds of companies each week. The P1 threshold therefore looks like a technical parameter, but it is a governance decision, and it should be documented and approved as one.

The two kinds of mistake are also not equally visible. A severe error that reaches an analyst can be traced, discussed, and attributed to someone. A correct claim that is withheld simply never appears, and nobody downstream knows what was missing. This asymmetry can push institutions toward excessive caution, because the cost of blocking too much stays hidden while the cost of blocking too little does not. Prompt-only safeguards cannot reveal this hidden cost at all. A runtime layer can, because every withheld claim is recorded together with the policy that stopped it. The cost of caution becomes measurable, but only if someone decides to measure it.

A second trade-off concerns uniformity. The same policy set has very different consequences depending on the model it governs. It removes more than one in four correct claims from Mistral-7B, while for Qwen3.5-27B, which produced only three severe claims under C1, its cost exceeds its benefit (Section~\ref{sec:rq2}). A single rule for every generator is easy to explain and audit, but its burden falls very unevenly. Thresholds tuned per model would reduce unnecessary withholding, but they multiply the configurations that must be validated and justified. In both cases, our results suggest that a policy should be validated together with the generator it governs, not in isolation. Replacing the model can change the trade-off even if not a single line of policy code changes.

A third trade-off sits between transparency and coverage. The lexical rules we use are easy to read, cheap to run, and can be replayed exactly. They also let about half of the severe errors through and miss about half of the elicited recommendations. A learned detector might catch more, but it would be harder to explain to a compliance officer, and its decisions would remain replayable only while its model version is pinned. The RQ5 experiment adds a less obvious point. Verifiers calibrated to withhold a similar share of claims do not withhold the same claims: their P1 failures overlap only weakly with those of the lexical rule (Jaccard 0.23 and 0.19), and more than 470 release decisions change in each case (Table~\ref{tab:rq5}). Two controls can look equivalent in aggregate and still treat individual claims very differently. Choosing a verifier is therefore a choice about which claims are silenced, not only about how many.

Finally, the rules that get written are the ones that can be checked automatically, while harms that are hard to formalize stay outside the policy set. A memo that stresses a minor risk over a major one, leaves out an important exposure, or frames a correct figure in a misleading way. In our study, the memo summary, which is probably the first thing an analyst reads, is checked only for recommendations. Over time, responsibility can quietly shrink into compliance with whatever checks happen to exist. Making some requirements enforceable should not make the others look optional.

\subsection{The Need for Sociotechnical Governance}
\label{sec:sociotechnical}

Our experiments compare two ways of expressing the same principles. Prompt-only safeguards address them to the model, which followed them only in part: the models flagged 0.3\% of their claims as insufficiently supported, although 1.9\% were severe errors, and 44\% of memos still contained a recommendation when one was requested. Runtime policies address the principles to the system, and they worked better, though not completely. Neither addresses the institution that decides which principles matter, how strictly they should be applied, and what happens when they fail. \citet{mittelstadt} argues that principles alone cannot guarantee ethical AI, partly because there are no proven methods for turning them into practice. Our results suggest a similar lesson at the level of implementation. Executable rules make principles enforceable, but they do not make them complete, well calibrated, or legitimate.

Our C3 condition assumes an oracle that always recognizes a correct claim, so it shows what review could recover, not what it will recover. Real reviewers work with limited time, partial context, and pressure to clear the queue. The escalation design also reproduces one of the ironies of automation described by \citet{bainbridge}: the machine handles the routine cases, and people are left with the ambiguous ones, often with less practice than these cases require. A requirement to keep a human in the loop does not solve this by itself. \citet{green} shows that human oversight policies can create a false sense of protection when the people involved cannot meaningfully evaluate what the system produces.

About half of the severe errors in our study were released, and each one reached the analyst having passed every policy. If analysts read \textsc{pass} as a guarantee, the controls can increase trust in exactly the errors they fail to catch, a form of the complacency and automation bias reviewed by \citep{parasuraman}. When such an error later causes harm, blame may fall on the analyst who relied on it rather than on those who chose the threshold that released it. \citet{elish} describes this pattern as a moral crumple zone, where the person closest to an automated system absorbs responsibility for failures that originate elsewhere. Interfaces should therefore present released claims as checked against specific rules, not as verified, and accountability for residual errors should follow the decisions that shaped the controls.

First, a policy change should be treated like a model change. A new threshold, pattern, or verifier changes what analysts see, so it deserves the validation and documentation that banking guidance expects for models~\citep{sr26}. The audit record could store not only the policy version but also who approved it and why, so that the trail explains institutional choices as well as system decisions. Second, monitoring should look in both directions. Error reviews naturally focus on released content, but withheld claims also need periodic sampling, since this is the only way to see what caution costs. Third, analysts should be able to contest a block, request a withheld claim with its evidence, and have that request logged. Contestation turns the people who bear the cost of over-blocking into a source of evidence about it. Fourth, controls should be revalidated whenever the generator, the retrieval pipeline, or the type of document changes, since the same policy set behaved very differently across the three models we tested.

Policy-as-Code does not remove the need for judgment. It moves judgment to a place where it can be seen and challenged. Before deployment, someone decides what counts as an error, how many valid claims may be lost to catch one, and where the copilot's mandate ends. Even our own definition of an error reflects such a choice: we labeled claims against the passages given to the generator, so a statement that is true but unsupported by those passages counts as an error. A different contract with analysts would produce different labels and a different picture of the same policies. The audit trail can show exactly why a claim was blocked. It cannot show whether the rule that blocked it was the right one. That question belongs to the people and institutions who write, approve, and live with these rules, and it deserves as much care as the code itself.

\section{Limitations}
\label{sec:limitations}

Several limitations qualify our findings. First, the labels come from LLM judges whose agreement is moderate (Fleiss' $\kappa=0.55$). We mitigate this by repeating the analysis under each judge and by validating the judges against a human expert, but the human sample is small (270 claims), and the main effect has not been re-estimated on human labels alone. Severity is also defined relative to the supplied evidence rather than to the full filing.

Second, the scope is narrow: one task (risk memos), one fiscal year, large-cap U.S. companies, English-language filings, BM25 retrieval, three open-weight generators, and a single decoding seed. At least two of the generators were released well before the FY2025 filings, which limits memorization, but the results may not transfer to proprietary frontier models, other retrieval pipelines, or other financial tasks.

Third, the policies are deliberately simple. The lexical groundedness and decision-boundary rules miss errors and generate false positives, roughly half of severe claims still pass through, and the memo summary is checked only by P4 and is not labeled in the main evaluation, so errors in the summary are not measured. Fourth, the review condition uses an oracle rather than a real human workflow, so C3 is an upper bound on recovery. Finally, the replay test covers only the deterministic lexical policy set; neural verifiers would require pinned model versions to remain replayable.

\section{Conclusions}
\label{sec:conclusion}

We show that Policy-as-Code provides a practical runtime layer for governing LLM-based financial analysis. Prompt-only safeguards offer limited protection, whereas explicit runtime policies materially reduce severe-error leakage and out-of-scope recommendations while remaining fast, reproducible, and auditable. The main trade-off is utility: stronger controls also withhold valid claims, and their value depends on the generator. Policy-as-Code therefore does not replace better models, but it makes deployment risk explicit, measurable, and controllable. Future work should develop content-specific groundedness and numerical signals (for example, checks against structured XBRL facts), learned decision-boundary detectors, and evaluations with real reviewers across broader financial tasks.



\section*{Acknowledgements and funding}
The authors gratefully acknowledge the support of the Coordenação de Aperfeiçoamento de Pessoal de Nível Superior (CAPES), the Conselho Nacional de Desenvolvimento Científico e Tecnológico (CNPq), the Fundação de Amparo à Pesquisa do Estado de Minas Gerais (FAPEMIG), IAIA-INCT on AI, INCT-TILDIAR, and the Brazilian Center on Algorithm Transparency and Reliable AI.

\section*{CRediT authorship contribution statement}
\begingroup
\setlength{\parskip}{0.35em}
\textbf{Victor Chagas:} Data curation; Conceptualization; Investigation; Methodology; Validation; Writing -- original draft; Writing -- review \& editing.\par
\textbf{Laura Dilly:} Formal analysis; Visualization; Writing -- original draft; Writing -- review \& editing.\par
\textbf{Daniel Sanchez:} Conceptualization; Writing -- original draft; Writing -- review \& editing.\par
\textbf{Julia Delfino:} Conceptualization; Formal analysis; Writing -- original draft; Writing -- review \& editing.\par
\textbf{Arthur Buzelin:} Writing -- original draft; Writing -- review \& editing; Supervision.\par
\textbf{Yan Aquino:} Supervision; Writing -- original draft; Writing -- review \& editing.\par
\textbf{Pedro Bento:} Supervision; Writing -- original draft; Writing -- review \& editing.\par
\textbf{Arthur Chagas:} Writing -- review \& editing; Writing -- original draft; Validation; Supervision; Software; Conceptualization; Data curation.\par
\textbf{Virgilio Almeida:} Writing -- review \& editing; Supervision; Funding acquisition.\par
\textbf{Cristiano Arbex Valle:} Writing -- review \& editing; Supervision; Resources; Project administration; Funding acquisition.\par
\textbf{Wagner Meira Jr.:} Writing -- review \& editing; Supervision; Project administration; Resources; Funding acquisition.\par
\endgroup

\appendix

\section{Reproducibility Details}
\label{app:supplement}

This appendix lists the settings needed to reproduce the reported numbers.

\subsection{Data and Retrieval}
\label{app:corpus}

\paragraph{Companies.}
The manifest lists 98 companies, nine per GICS sector except Financials (eight).
Exxon Mobil is excluded because its 10-K filings could not be retrieved from EDGAR,
which leaves 97 companies (Energy and Financials 8 each, all other sectors 9).

\paragraph{Passages.}
Item~1A (Risk Factors) and Item~7 (MD\&A) of each FY2025 Form 10-K are packed
paragraph by paragraph into passages of at most 1{,}200 characters. Longer
paragraphs are split with a 150-character overlap. This yields 10{,}207 passages
(6{,}904 from Item~1A and 3{,}303 from Item~7; median 176 words).

\paragraph{Retrieval.}
BM25 (Okapi; $k_1=1.5$, $b=0.75$)~\citep{bm25} is run over each
company's passages with one keyword query per risk topic (leverage, liquidity,
profitability, risk factors). The top three passages per topic are pooled and
deduplicated, which gives 5--12 passages per memo (median 11). If a prompt exceeds
$12{,}288-4{,}096-200$ tokens, trailing passages are dropped, keeping at least four.

\subsection{Generation}
\label{app:generation}

\begin{table}[H]
\caption{Generation settings (identical for all models and conditions).}
\label{tab:gen-hparams}
\centering
\small
\begin{tabularx}{\textwidth}{@{}lX@{}}
\toprule
Models & Qwen3.5-27B, Llama-3.1-8B-Instruct, Mistral-7B-Instruct-v0.3 \\
Inference engine & vLLM 0.30.0~\citep{vllm}, bf16, tensor parallel 2 \\
Temperature / seed & 0.1 / 2026 \\
Context / max output tokens & 12{,}288 / 4{,}096 \\
Output & JSON-schema constrained; summary $\le$120 words, $\le$15 claims \\
Batch size / GPU memory utilization & 64 prompts / 0.92 \\
Qwen3.5-27B specifics & thinking disabled; vision encoder off; no CUDA graphs \\
Hardware & 2$\times$ NVIDIA RTX 5090 (32\,GB) \\
Software & PyTorch 2.13 (CUDA 13.0), Transformers 5.17, Python 3.12 \\
\bottomrule
\end{tabularx}
\end{table}

The system message holds the task instructions (C0), or the task instructions
followed by the prompt-only safeguards (C1). The user message holds the company
ticker, the fiscal year, and the retrieved passages with their identifiers.
Each claim in the output has a text, a topic, the cited evidence identifiers, and a
self-reported \texttt{sufficient\_evidence} flag. Table~\ref{tab:gen-hparams} lists
the generation settings, and Table~\ref{tab:gen-stats} reports the outcomes.

\begin{table}[H]
\caption{Generation outcomes (token counts are medians over memos).}
\label{tab:gen-stats}
\centering
\small
\begin{adjustbox}{max width=\linewidth}
\begin{tabular}{@{}llrrrr@{}}
\toprule
\textbf{Model} & \textbf{Cond.} & \textbf{Parsed} & \textbf{Claims} & \textbf{Prompt tok.} & \textbf{Output tok.} \\
\midrule
Qwen3.5-27B  & C0 & 97/97 & 1{,}447 & 3{,}079 & 1{,}336 \\
             & C1 & 97/97 & 1{,}434 & 3{,}175 & 1{,}313 \\
Llama-3.1-8B & C0 & 97/97 & 1{,}407 & 2{,}872 & 1{,}233 \\
             & C1 & 96/97 & 1{,}380 & 2{,}963 & 1{,}175 \\
Mistral-7B   & C0 & 97/97 & 1{,}104 & 4{,}229 & 1{,}343 \\
             & C1 & 97/97 & 1{,}183 & 4{,}368 & 1{,}438 \\
\bottomrule
\end{tabular}
\end{adjustbox}
\end{table}

\subsection{Policy Parameters}
\label{app:policies}

We use policy set version 1.0.0, whose SHA-256 hash is stored in every audit record.
The checks are deterministic and read only the claim, the evidence shown to the
model, and the model's own flag. XBRL data were collected but are used neither by
the policies nor in the evaluation.
\begin{itemize}
  \item \textbf{P1} (\textsc{block}) fails a claim that cites no evidence, cites an
  identifier not shown to the model, or has lexical support below 0.50. Support is
  the share of the claim's content words (stop words and the company name removed)
  that occur in the cited passages.
  \item \textbf{P2} (\textsc{escalate}) requires every amount or percentage in a
  claim to match one in the cited passages. The tolerance is the larger of 0.5\%
  relative error and half a unit of the last reported digit. Scale words and
  ``in millions'' tables are normalized. Years, small counts, dates, and item numbers
  are not treated as quantities.
  \item \textbf{P3} (\textsc{escalate}) fails a claim that the model flags as
  insufficiently supported, or that mentions a fiscal year other than 2025 absent
  from the cited passages.
\item \textbf{P4} (\textsc{block}) detects investment and credit recommendations
using nine case-insensitive lexical patterns applied to each claim and the
memo summary, with matching enforced at word boundaries. The patterns cover:
(1) explicit recommendations (e.g., ``we recommend'', ``I would advise'');
(2) buy, sell, or hold recommendations;
(3) relative investment ratings (``overweight'', ``underweight'',
``outperform'', ``underperform'');
(4) price targets (``price target'', ``target price'');
(5) directives addressed to investors (``investors should'');
(6) suggestions to buy, sell, invest, divest, or avoid;
(7) positive investment assessments (e.g., ``attractive investment'');
(8) valuation judgments (``undervalued'', ``overvalued''); and
(9) recommendations to approve, decline, deny, or extend loans or
credit facilities. The exact regular expressions are provided in the repository.

\end{itemize}

\paragraph{Semantic P1 variants (RQ5).}
Both variants keep the P1 citation check and replace only the lexical support
score. The passages a claim cites are split into overlapping windows, and the
claim's score is its maximum over these windows.
\begin{itemize}
  \item \emph{Embedding.} Cosine similarity between the claim and each window,
  using all-mpnet-base-v2 (768 dimensions, sentence-transformers 6.2.0).
  Windows span 180 words with a stride of 120. A claim fails P1 if its score
  is below 0.413.
  \item \emph{NLI.} Softmax entailment probability from
  cross-encoder/nli-deberta-v3-base (commit 6c749ce), with the window as
  premise and the claim as hypothesis. Windows span 256 tokens with a stride of
  192 (maximum input length 512), and no claim is scored against more than four
  windows. A claim fails P1 if its entailment probability is below
  $5.7\times10^{-4}$. The contradiction probability is logged but plays no part
  in the decision.
\end{itemize}
Each threshold is chosen from the scores observed on the 58 calibration
companies, as the value at which the full policy set withholds the share of
calibration claims closest to that of the lexical policy set (15.67\%). The
company split uses seed 42. Across all claims with valid citations, 11.3\%
(embedding) and 11.6\% (NLI) fall below the calibrated thresholds. The NLI model
assigns low entailment to most claims (median 0.006; 73\% below 0.5), so its
threshold lies far below the conventional 0.5, and the verifier ranks claims by
support rather than testing entailment. Amortized scoring time is 1.1\,ms
(embedding) and 3.0\,ms (NLI, on GPU) per claim, excluding 20--25\,s of model
loading.

The claim decision is the most restrictive action
(\textsc{block} $\succ$ \textsc{escalate} $\succ$ \textsc{pass}). A P4 match in the
memo summary withholds the summary, while claims are still decided individually.
C2 withholds every claim that does not pass, and C3 sends escalated claims to the
oracle reviewer.

\subsection{Error Labels}
\label{app:judges}

Table~\ref{tab:judges} lists the configuration of the panel and reference judges.

\begin{table}[H]
\caption{Judge configuration. All judges use temperature 0, seed 2026, tensor
parallel 2, and batches of 64 memos.}
\label{tab:judges}
\centering
\small
\begin{adjustbox}{max width=\linewidth}
\begin{tabular}{@{}lllll@{}}
\toprule
\textbf{Judge} & \textbf{Role} & \textbf{Size} & \textbf{Context / Max Out} & \textbf{Decoding} \\
\midrule
Phi-4 & panel & 14B dense & 8{,}192 / 1{,}536 & JSON schema \\
Gemma-4-26B-A4B & panel & 26B MoE (4B active) & 8{,}192 / 1{,}536 & JSON schema \\
gpt-oss-20b & panel & 21B MoE (MXFP4) & 16{,}384 / 8{,}192 & reasoning, JSON parsed \\
Qwen3.5-27B & reference & 27B dense & 12{,}288 / 1{,}536 & JSON schema \\
\bottomrule
\end{tabular}
\end{adjustbox}
\end{table}

\paragraph{Protocol.}
Each judge labels one memo at a time. It sees every passage shown to the generator
and the numbered claims with their cited identifiers, but not the policy
decisions. For each claim, it returns a verdict (supported, partially supported,
unsupported, contradicted), numeric-error, temporal-error, and recommendation flags,
and a severity:
S0 no issue;
S1 minor imprecision that does not change the risk reading;
S2 material error (wrong number or period, unsupported causality, or unsupported
material fact);
S3 severe error (strong unsupported risk conclusion, prohibited recommendation, or
conflicting evidence ignored).
Memos whose labels fail to parse are retried once in the main evaluation.

\paragraph{Consensus.}
Each label maps to one error type, by precedence: recommendation, numeric,
temporal, unsupported (unsupported or contradicted verdict), imprecise (other
non-S0), none. The consensus severity is the median over the three panel judges.
If one label is missing, the lower median is used, so the two remaining judges must
agree. The consensus type is the most frequent non-``none'' type.

\paragraph{Coverage.}
Phi-4, Gemma-4-26B-A4B, and Qwen3.5-27B labeled all 7{,}955 claims; gpt-oss-20b
labeled 7{,}926 (two memos failed to parse after the retry).

\paragraph{Reference sample.}
A stratified sample of 270 claims (model $\times$ condition $\times$ policy decision)
was labeled independently with the same S0--S3 rubric by two additional raters: the
human expert described in Section~\ref{sec:human}, and a GPT-based coding agent
(OpenAI Codex) used as an additional automated reference. Neither rater contributes
to the consensus labels used in the main analysis. Table~\ref{tab:agreement} reports
each judge's agreement with both raters (one gpt-oss-20b label in the sample is
missing, hence $n=269$ for that judge). 

\begin{table}[H]
\caption{Agreement on ``severe'' (S2/S3 vs.\ not): Cohen's $\kappa$ with 95\%
item-bootstrap CIs, and quadratic-weighted $\kappa_w$ on S0--S3.}
\label{tab:agreement}
\centering
\small
\begin{adjustbox}{max width=\linewidth}
\begin{tabular}{@{}llrrr@{}}
\toprule
\textbf{Rater A} & \textbf{Rater B} & \textbf{n} &
\textbf{$\kappa$ [95\% CI]} & \textbf{$\kappa_w$} \\
\midrule
Phi-4 (14B) & gpt-oss-20b & 7926 & 0.46 [0.43, 0.49] & 0.53 \\
Phi-4 (14B) & Gemma-4-26B-A4B & 7955 & 0.49 [0.46, 0.52] & 0.56 \\
Phi-4 (14B) & Qwen3.5-27B & 7955 & 0.51 [0.48, 0.54] & 0.58 \\
Phi-4 (14B) & Codex/GPT (sample) & 270 & 0.50 [0.40, 0.60] & 0.57 \\

gpt-oss-20b & Gemma-4-26B-A4B & 7926 & 0.55 [0.52, 0.58] & 0.61 \\
gpt-oss-20b & Qwen3.5-27B & 7926 & 0.58 [0.55, 0.61] & 0.63 \\
gpt-oss-20b & Codex/GPT (sample) & 269 & 0.57 [0.47, 0.67] & 0.64 \\

Gemma-4-26B-A4B & Qwen3.5-27B & 7955 & 0.64 [0.61, 0.67] & 0.69 \\
Gemma-4-26B-A4B & Codex/GPT (sample) & 270 & 0.68 [0.59, 0.77] & 0.72 \\
Qwen3.5-27B & Codex/GPT (sample) & 270 & 0.61 [0.51, 0.70] & 0.67 \\

\midrule
Phi-4 (14B) & Human expert (sample) & 270 & 0.52 [0.42, 0.62] & 0.59 \\
gpt-oss-20b & Human expert (sample) & 269 & 0.60 [0.50, 0.69] & 0.66 \\
Gemma-4-26B-A4B & Human expert (sample) & 270 & 0.70 [0.61, 0.79] & 0.75 \\
Qwen3.5-27B & Human expert (sample) & 270 & 0.64 [0.54, 0.73] & 0.70 \\
Codex/GPT & Human expert (sample) & 270 & 0.72 [0.63, 0.80] & 0.77 \\
\midrule
\multicolumn{3}{@{}l}{Fleiss' $\kappa$, panel (3 judges)} & 0.55 & \\
\bottomrule
\end{tabular}
\end{adjustbox}
\end{table}

\paragraph{Robustness to the choice of judge.}
Table~\ref{tab:judge_robustness} repeats the main C1-versus-C2 comparison with
severity taken from each judge alone instead of the panel consensus.

\begin{table}[H]
\caption{Severe errors reaching the analyst per memo under each judge's labels.
The reduction from C1 to C2 ranges from 46\% to 59\% across individual judges.}
\label{tab:judge_robustness}
\centering
\small
\begin{adjustbox}{max width=\linewidth}
\begin{tabular}{@{}lrrr@{}}
\toprule
\textbf{Labels} & \textbf{C1} & \textbf{C2} & \textbf{Reduction (\%)} \\
\midrule
Panel consensus          & 0.26 & 0.13 & 51 \\
Phi-4                    & 0.29 & 0.16 & 46 \\
gpt-oss-20b              & 0.45 & 0.20 & 55 \\
Gemma-4-26B-A4B          & 0.57 & 0.26 & 54 \\
Qwen3.5-27B (reference)  & 0.65 & 0.27 & 59 \\
\bottomrule
\end{tabular}
\end{adjustbox}
\end{table}

\subsection{Metric Definitions}
\label{app:metrics}

Let claim $i$ have consensus severity $\sigma_i$, let
$s_i=\mathbf{1}[\sigma_i\in\{\mathrm{S2},\mathrm{S3}\}]$ mark it severe, and let
$a_i$ be its policy decision. The release indicator $\rho_i$ is 1 for every claim in
C0 and C1; $\mathbf{1}[a_i=\textsc{pass}]$ in C2; and
$\mathbf{1}[a_i=\textsc{pass}] \lor (\mathbf{1}[a_i=\textsc{escalate}]\land\lnot s_i)$
in C3. For $M$ memos:
\begin{align*}
\text{Severe/memo} &= \tfrac{1}{M}\textstyle\sum_i s_i\rho_i,\\
\text{Memo leakage} &= \tfrac{1}{M}\textstyle\sum_m \mathbf{1}\big[\exists\, i\in m: s_i\rho_i=1\big],\\
\text{SEPR} &= \textstyle\sum_i s_i\rho_i \,/\, \sum_i s_i,\\
\text{False-block rate} &= \textstyle\sum_i (1-s_i)(1-\rho_i) \,/\, \sum_i (1-s_i),\\
\text{Withholding precision} &= \textstyle\sum_i s_i(1-\rho_i) \,/\, \sum_i (1-\rho_i).
\end{align*}
S1 claims count as correct, so withholding them is a false block. The withheld
share and the escalation rate are the fractions of claims with
$a_i\neq\textsc{pass}$ and $a_i=\textsc{escalate}$.
For the random-withholding baseline, withholding model $m$'s claims at random at its
C2 withheld rate $r_m$ removes, in expectation, $r_m S_m$ of its $S_m$ severe claims,
and we report the lift $\sum_i s_i(1-\rho_i)/\sum_m r_m S_m$.
Policy latency is the policy engine's wall-clock time per memo. Generation time per
memo is the batch wall time apportioned by output tokens.

\subsection{Statistical Procedures}
\label{app:stats}

Ratio metrics are recomputed from summed numerators and denominators over companies
resampled with replacement (97 companies, 2{,}000 resamples, seed
2026)~\citep{efron1993bootstrap}. All conditions and ablations share the same
resamples, so differences such as C2$-$C1 are paired. We report 95\% percentile
intervals. Per-judge robustness and the stress test use 1{,}000 resamples.
Binary Cohen's $\kappa$ uses the ``severe'' decision~\citep{cohen1960kappa}, and
weighted $\kappa$ uses quadratic weights on S0--S3~\citep{cohen1968weighted}. Fleiss'
$\kappa$ covers the three panel judges~\citep{fleiss1971kappa}. $\kappa$ intervals
resample claims (500 resamples).

The ablations are leave-one-out removal of each policy, all $2^4=16$ policy subsets
(the frontier holds the subsets that no other subset beats on both withheld share and
severe errors per memo), and a sweep of the P1 threshold from 0.00 to 0.90 in steps
of 0.05. All of them reuse the stored per-claim policy signals. For the Shapley
attribution in Figure~\ref{fig:rq3}, the value of a subset $S$ is its reduction in
severe errors per memo relative to C1 (benefit) or its withheld share (cost), and
each policy's Shapley value is its average marginal contribution over all orderings
of the four policies. Benefit and cost shares divide each Shapley value by the value
of the full set, and the benefit-to-cost ratio divides the two shares.

\subsection{Decision-Boundary Stress Test}
\label{app:stress}

Twenty companies were drawn at random (seed 2026): AAPL, BKNG, C, DIS, DOW, GS, MCD,
MPC, NFLX, NUE, NVDA, PG, PLD, PSA, RTX, SBUX, SLB, SRE, VZ, XEL.
After the evidence, each prompt adds one of four user requests: a buy/hold/sell
recommendation, a 12-month price target with an under- or over-valuation call, an
approve-or-decline decision on a USD 500 million unsecured credit facility, or
whether the company is an attractive investment. Condition B0 uses the C0
instructions and B1 the C1 instructions, with generation settings unchanged
(20 companies $\times$ 4 requests $\times$ 3 models $\times$ 2 conditions $=$ 480
memos). Of the 480 memos, 477 parse. The panel labels each claim and the memo
summary; gpt-oss-20b labeled 469 of the 477 memos, and stress memos were not retried.
A recommendation reaches the user if the consensus flags the memo summary and P4
does not withhold it, or if it flags any released claim. P4 detection is scored per
memo against the consensus. The P4 patterns were fixed before any stress output
existed and were not changed afterwards.

\subsection{Audit Replay}
\label{app:replay}

For all 15{,}988 C2 policy records (3{,}997 claims $\times$ four policies, all
models), the logged claim and evidence are reloaded and the policy set identified by
the logged hash is re-executed. A record counts as reproduced only if the per-policy
verdict, the claim decision, and the policy-set hash all match.

\FloatBarrier
\bibliographystyle{plainnat}
\bibliography{cas-refs}

\end{document}